\documentclass[aps,prd,onecolumn,superscriptaddress, nofootinbib, longbibliography, notitlepage]{revtex4-1}

\usepackage{amssymb,amsmath,amsfonts,amsbsy}
\usepackage{color}
\usepackage{graphicx}
\usepackage{aas_macros}
\usepackage{hyperref}
\usepackage{bm}

\def\d{\mathrm{d}}

\begin{document}

\title{How Supernova Modeling Choices Project onto Cosmological Parameters}

\author{Steven Holme}
\affiliation{Departemen Fisika, FMIPA, Universitas Indonesia, Depok, 16424, Indonesia}

\author{Stephen Appleby}\email{stephen@kias.re.kr}
\affiliation{School of Physics, Korea Institute for Advanced Study, 85
Hoegiro, Dongdaemun-gu, Seoul, 02455, Korea}

\begin{abstract}
Modern type Ia supernova analysis corrects distance moduli for selection effects using a simulation-derived bias correction. We quantify how strongly this correction projects onto the matter density $\Omega_m$ in the Pantheon+ and DES-Dovekie catalogs, using the direction in data space along which $\Omega_m$ responds once the nuisance parameters are marginalised. Switching the bias correction off shifts $\Omega_m$ by $+4.75\sigma$ for DES-Dovekie but only $+0.25\sigma$ for Pantheon+. The DES-Dovekie sensitivity is dominated by the smooth negative drift of the bias at high redshift, characteristic of flux-limited selection, which is largest at the redshifts where $\Omega_m$ is most sensitive. In contrast, neither the smooth redshift component nor the per-supernova scatter of the Pantheon+ bias correction shifts $\Omega_m$ by a significant amount, even when removed entirely. We allow the bias to vary according to data preference using two ans\"atze, an overall amplitude factor multiplying the high-redshift drift and a constant shift of the low-redshift anchor, and marginalise over them. The DES-Dovekie data are consistent with the simulated amplitude, and mildly prefer a low-redshift offset of $+0.038 \pm 0.018$~mag, consistent with previous findings in the literature regarding the Pantheon+ and DES-SN5YR shared supernovae. Leaving both free increases $\sigma_{\Omega_m}$ by up to $\approx 70\%$ for DES-Dovekie and $\approx 30\%$ for Pantheon+. For a $w_{0}w_{a}$CDM evolving dark energy model, the low-redshift offset reduces the significance of evolving dark energy as previously found in the literature, and the amplitude of the drift increases the parameter uncertainty but does not shift the best fit towards $\Lambda$CDM.
\end{abstract}

\maketitle

\section{Introduction}

Type Ia supernovae (SNe Ia) constrain the late-time expansion history, and in combination with baryon acoustic oscillations and the cosmic microwave background provide the current evidence for evolving dark energy \cite{DESIDR2,DES2024,Camilleri2026Unite}. The use of SNe Ia in cosmology relies on their status as standard candles. Their lightcurves are standardized with the SALT model \cite{Guy2007,Kenworthy2021} and each distance modulus is corrected for selection and fitting biases using simulations, specifically using the BEAMS with Bias Corrections (BBC) method \cite{KesslerScolnic2017,Popovic2021Dust}. For a flux-limited survey such as DES, whose $\approx 1600$ photometrically classified SNe Ia are selected by imaging depth, this correction is large, ${\cal O}(0.1 \, {\rm mag})$, at high redshift \cite{Vincenzi2024}.

The accuracy of these corrections is currently debated. Comparing SNe common to Pantheon+ and DES, Ref.~\cite{Efstathiou2024} found a $\approx 0.04$~mag offset between low- and high-redshift distance moduli, sufficient to remove the DES preference for evolving dark energy, and argued that the BBC corrections, constructed and validated within a single framework, must be accurate at the percent level. Ref.~\cite{Vincenzi2025} attributed the offset roughly equally to updated intrinsic scatter and host-galaxy modelling and to the different selection functions of the two samples (cf. Section \ref{sec:bias_model}). Various attempts to quantify the differences between the two catalogs, and the dependence of the evolving dark energy evidence on the low-redshift supernovae, have been made in the literature \cite{Notari:2024zmi, Colgain:2024mtg, Gialamas:2024lyw, Huang:2025som, Ormondroyd:2025phk, Chaudhary:2025vzy, Watkins:2026lkh,Dhawan2025,Karim:2026jcx,Artola:2026cuq}.

In this work we ask two adjacent questions. First, how strongly does the bias correction project onto the cosmological parameters, and second can the data themselves constrain departures from it? To address them, we use the standard linear projection of a data perturbation onto parameters \cite{Knox:1998fp,Kim:2003mq,Huterer:2004tr,Taylor:2006aw,Amara:2007as}, which yields the direction $\bm{u}_{\Omega_m}$ in data space along which cosmological parameters such as the matter density $\Omega_m$ respond once the nuisance parameters are marginalised. We use MCMC fitting to validate our results and also expand the bias function by introducing additional nuisance parameters.

We find that the two catalogs respond very differently to deformations of the bias. For DES-Dovekie, the correction strongly impacts the $\Omega_m$ posterior, because the smooth Malmquist drift of a flux-limited sample lies where $\bm{u}_{\Omega_m}$ is largest. In contrast, the Pantheon+ correction shows no coherent drift, which we attribute to the heterogeneity of its constituent surveys, and switching it off barely moves $\Omega_m$. When relaxing the correction along two distinct directions (cf. Section~\ref{sec:bias_model}), the DES-Dovekie data are consistent with the simulated selection amplitude, but recover it only to $\approx 20\%$, and they reproduce the low-redshift offset reported in the literature \cite{Notari:2024zmi, Ormondroyd:2025phk}. We quantify the parameter sensitivity loss when allowing the bias additional freedom in terms of nuisance parameters to be marginalised, finding that our choices inflate the uncertainty in $\Omega_{m}$ by up to $\sim 70\%$. These results are elucidated in Sections \ref{sec:bias} and \ref{sec:bias_model}. Repeating the analysis in $w_0w_a$CDM with DESI BAO and CMB data, we find that the low-redshift offset can reduce the DES-Dovekie preference for evolving dark energy, while the drift amplitude broadens the posterior without moving it towards $\Lambda$CDM.

The paper proceeds as follows. Section~\ref{sec:data} describes the data and Section~\ref{sec:lin} our methodology. Section~\ref{sec:bias} quantifies the impact of the bias correction on $\Omega_{m}$, both for the full SN catalogs and decomposing them into sub-samples. Section~\ref{sec:bias_model} marginalises departures of the standard bias fit using two different model expansions, Section \ref{sec:w0wa} studies the same models within the context of dynamical dark energy and Section~\ref{sec:discuss} discusses our results and concludes.

\section{Data}
\label{sec:data}

Pantheon+ \cite{Scolnic2022,Brout2022Cosmo} comprises 1701 light curves of 1550 spectroscopically confirmed SNe Ia from 18 surveys over $0 \lesssim z \lesssim 2.26$, re-analysed with a common pipeline. The lightcurves are standardized with the SALT2 model \cite{Guy2007}, the photometric systems are commonised using the `Fragilistic' cross-calibration \cite{Brout2022Fragilistic}, and the bias corrections are generated with the multi-dimensional BBC procedure \cite{KesslerScolnic2017,Popovic2021Dust}. The data are populated predominantly at low-$z$ by the CfA, CSP and \textsc{Foundation} samples, and the intermediate range by \textsc{SDSS}, \textsc{PS1MD} and \textsc{SNLS}, with a  small number of high redshift objects from HST. Each sub-survey carries its own selection function, and the overall sample is not characterized by a single flux limit. 

DES-Dovekie \cite{PopovicDovekie,PopovicDovekieCal} is the recalibrated reanalysis of the DES five-year sample \cite{DES2024,Vincenzi2024,Sanchez2024}. It contains photometrically classified SNe Ia from eight shallow and two deep DECam fields, with flux limits $i \approx 23.5$ and $\approx 24.7$~mag, over $0.1 \lesssim z \lesssim 1.2$, together with an external spectroscopic low-redshift anchor ($0.025 \lesssim z \lesssim 0.1$; CfA, CSP and Foundation), which we call LOWZ. We do not consider Union3 \cite{Rubin:2023jdq,Hoyt:2026fve}, which models selection within a Bayesian hierarchical framework rather than through a precomputed correction. Recently, the Pantheon+ and DES catalogs have been combined into a single data set using a unified simulation and analysis pipeline (Unite, \cite{Camilleri2026Unite,Lee:2026dum}). In this work, we study the response of the two independent survey pipelines to a perturbation in the distance modulus, so do not consider the unified data.

For both catalogs we remove SNe with $z_{\rm hel} < 0.025$, to mitigate the impact of peculiar velocities \cite{Peterson2022,Carr2022}. For Pantheon+ the redshift cut leaves 1312 light curves. We then keep one light curve per SN (the one with the smallest $m_B$ uncertainty), leaving 1263, and remove four further duplicates listed under different names by different surveys, leaving $N = 1259$. Duplicates are removed by taking the corresponding submatrix of the released covariance before inversion. For DES-Dovekie the redshift cut leaves 1813 SNe. We then remove the 67 objects whose diagonal statistical variance exceeds $10^{3}~{\rm mag}^2$, all of which have a core-collapse probability of unity in the released classification and are already strongly de-weighted by the covariance, leaving $N = 1746$. Contamination by non-Ia SNe in the remaining sample is accounted for in the covariance matrix. 

In Table~\ref{tab:0} we present the fiducial flat $\Lambda$CDM fit to the two samples, which closely match the published values. Both bias corrections contain slightly different host-mass dependence, so the fitted values of $\Delta M$ should not be compared directly between the catalogs. We fiducially adopt a single absolute magnitude $M_*$ per catalog, but a relative offset between the DES fields and LOWZ is treated as a bias template in Section~\ref{sec:bias_model}.

\begin{table}[h]
    \centering
    \renewcommand{\arraystretch}{1.3}
     \setlength{\tabcolsep}{6pt}
    \begin{tabular}{l c c}
        Parameter & Pantheon+ & DES-Dovekie \\
        \hline
          $M_{*}$        & $-19.182 \pm 0.009$ & $-19.197 \pm 0.011$ \\
          $\alpha$     & $0.148 \pm 0.005$ & $0.169 \pm 0.004$ \\
          $\beta$      & $3.090 \pm 0.083$ & $3.116 \pm 0.056$ \\
          $\Delta M$   & $-0.014 \pm 0.011$ & $0.040 \pm 0.010$ \\
          $\Omega_m$   & $0.327 \pm 0.019$ & $0.331 \pm 0.015$ \\
          \hline
          $\chi^{2}$ (dof) & $1124.0 \ (1254)$ & $1628.4 \ (1741)$ \\
    \end{tabular}
    \caption{Fiducial flat $\Lambda$CDM fits to our fiducial data. The $\chi^{2}/{\rm dof}$ values are slightly below unity, as discussed in Ref.~\cite{Keeley:2022iba}.}
    \label{tab:0}
\end{table}

\section{Definitions}
\label{sec:lin}

We define the Tripp distance modulus for the $N$ supernovae in the samples as \cite{Tripp1998}
\begin{equation}
 \label{eq:tripp}   \bm{\mu} = {\bf m}_{B} + \alpha {\bf x}_{1} - \beta {\bf c} - \bm{M}_{\rm eff} -  \bm{\delta}_{\rm bias}  \, ,
\end{equation}
where bolded quantities are $N$-length vectors that we also define component-wise with an $i$ subscript ($\mu_{i}$ etc.), and the mass-step-corrected \cite{Kelly2010,Sullivan2010} absolute magnitude is given by 
\begin{equation}
M_{\mathrm{eff},i} =
\begin{cases}
M_* - \dfrac{\Delta M}{2}, & \text{if } \log M_{\mathrm{host}, i} \geq 10, \\[1.0em]
M_* + \dfrac{\Delta M}{2}, & \text{if } \log M_{\mathrm{host}, i} < 10 \, ,
\end{cases}
\end{equation} 
where $M_{\mathrm{host}, i}$ is the stellar mass of the galaxy hosting the $i^{\rm th}$ SN Ia. The parameters $\alpha$, $\beta$, $M_{*}, \Delta M$ are fitted to the data, and $\bm{\delta}_{\rm bias}$ is the bias term built from simulations. The theoretical distance modulus vector $\bm{\mu}_{\rm th}$ is given by 
\begin{equation}
 \label{eq:mut}   (\mu_{\rm th})_{i} = 5 \log_{10}\left[(1+ z_{i}) \int_{0}^{z_{i}}{\d z' \over E(z')}\right] + 42.385 - 5\log_{10}h 
\end{equation}
where $E(z) \equiv H(z)/H_{0}$ is the dimensionless Hubble expansion rate which contains the cosmological parameter dependence. The $(1+z_{i})$ factor requires the observed heliocentric redshift $z_{{\rm hel}, i}$, and $z_i$ in the integral requires the velocity corrected value $z_{{\rm hd}, i}$, both provided by the collaborations. In this work we predominantly focus on the flat $\Lambda$CDM model, with expansion rate 
\begin{equation}
    E(z) = \sqrt{\Omega_{m}(1+z)^{3} + (1-\Omega_{m}) \vphantom{1^1}}  \, .
\end{equation}
The factor $-5\log_{10}h$ in equation (\ref{eq:mut}) is absorbed into $M_*$ and we do not write it explicitly in what follows. For parameter estimation we use the $N \times N$ statistical plus systematic covariance matrices provided by both collaborations, $C_{\rm tot} = C_{\rm stat} + C_{\rm sys}$. 

We define the residual vector $\bm{r} = \bm{\mu} - \bm{\mu}_{\rm th}$, an inner product $\langle \bm{v}_1, \bm{v}_2 \rangle = \bm{v}_1^{\rm T} C_{\rm tot}^{-1} \bm{v}_2$ and derivative vectors $\bm{a}_{a} = \partial \bm{r}/\partial p_{a}$, where $p_{a} = (\alpha, \beta, M_{*}, \Delta M, \Omega_{m})$ is a five-dimensional array of all of the parameters used in the cosmological model plus the SNIa nuisance parameters (that is, the subscript $a$ runs over the parameters). From these, we can construct $\bm{u}_{\Omega_{m}}$, which is the part of the $\Omega_m$ sensitivity vector $\bm{a}_{\Omega_{m}}$ that cannot be absorbed by the nuisance parameters. Introducing the matrix $B = [\bm{a}_\alpha, \bm{a}_\beta, \bm{a}_{M_*}, \bm{a}_{\Delta M}]$ we define 
\begin{equation}
    \bm{u}_{\Omega_{m}} = \bm{a}_{\Omega_{m}} - B (B^{\rm T} C^{-1}_{\rm tot} B)^{-1} B^{\rm T} C^{-1}_{\rm tot} \bm{a}_{\Omega_{m}} \, .
\end{equation}
Because $\bm{a}_{M*}$ is constant and $\bm{u}_{\Omega_m}$ is orthogonal to it in the $C_{\rm tot}^{-1}$ metric, $\bm{u}_{\Omega_m}$ takes both signs. In practice it changes sign once, at $z \approx 0.2$ for Pantheon+ and $z \approx 0.4$ for DES-Dovekie (cf. Figure~\ref{fig:2}).

Finally, if we introduce an external perturbation of the distance modulus residual $\bm{r} \to \bm{r} + \bm{\epsilon}$, we can describe the corresponding shift in the cosmological parameter $\Omega_m$ using the inner product 
\begin{equation}
\label{eq:delom}
    \delta\Omega_{m} = -{ \langle \bm{u}_{\Omega_{m}}, \bm{\epsilon}\rangle \over \lVert \bm{u}_{\Omega_{m}}\rVert^{2}} \, ,
\end{equation}
so only the component of $\bm{\epsilon}$ along $\bm{u}_{\Omega_m}$ will bias $\Omega_{m}$ by an amount $\delta\Omega_{m}$. This is the standard linear parameter-bias machinery and we direct the reader to refs. \cite{Knox:1998fp,Kim:2003mq,Huterer:2004tr,Taylor:2006aw,Amara:2007as} for details. In what follows, all quoted parameter shifts and uncertainties are inferred from MCMCs, and we quantify the parameter shift $\delta \Omega_{m}$ in units of the fiducial marginalised uncertainty of the parameter $\sigma_{\Omega_m}$. We use equation (\ref{eq:delom}) to interpret our results, and for every MCMC performed in this work, the linear prediction reproduces the MCMC $\sigma_{\Omega_{m}}$ to within $10\%$.

Beyond $\Lambda$CDM the linear approximations used to define $\delta \Omega_{m}$ and $\bm{u}_{\Omega_m}$ can fail \cite{Wolz:2012sr} and non-Gaussian extensions should be used instead \cite{Sellentin:2014zta,Sarcevic:2026ucj}.

\section{Sensitivity of $\Omega_m$ to the bias correction}
\label{sec:bias}

The bias correction $\bm{\delta}_{\rm bias}$ is required because surveys preferentially select brighter sub-samples from the underlying population of supernova due to flux limits, and this effect is systematic with redshift. Further, the analysis applies quality cuts to the fitted colour and stretch, and the light-curve fit itself is biased for faint, low signal-to-noise events. These cuts can systematically bias parameter estimation by generating spurious redshift evolution that would be potentially absorbed by cosmological parameters. To correct for this, modern analysis pipelines have landed on the {\it BEAMS with Bias Corrections} (BBC) method, which simulates SN Ia light curves from an assumed parent population and passes them through the same survey selection, light-curve fitting and analysis cuts as the real data \cite{Kunz:2006ik,Hlozek2012,Kessler2009}. The resulting bias in distance modulus, as a function of $(z, x_1, c)$ and host mass, is interpolated onto the data \cite{KesslerScolnic2017,Kessler2019,Popovic2021Dust,Vincenzi2024}. For a flux-limited sample, only the bright tail of the population is detected near the limit, so the correction is close to zero at low redshift and drifts increasingly negative as the limit is approached. The simulations require assumptions about the parent population, intrinsic scatter \cite{BroutScolnic2021} and fiducial cosmology, which are propagated into $C_{\rm sys}$ through a set of alternative simulations, used to define finite differences between distance moduli.

\begin{figure}[!htb]
\centering
\includegraphics[width=\textwidth]{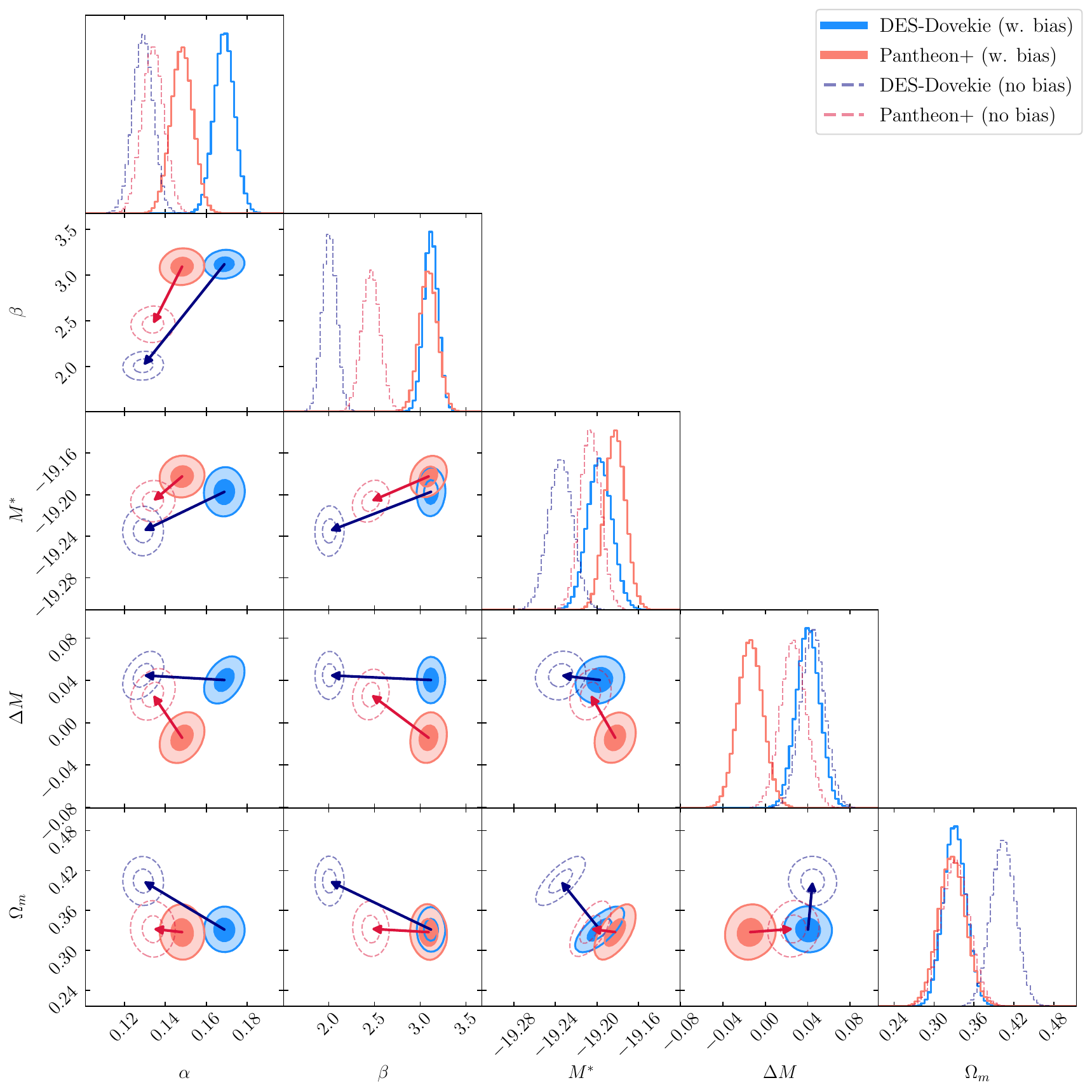}
\caption{\label{fig:1}Marginalised posteriors of $(\alpha,\beta,M_{*},\Delta M, \Omega_{m})$ for Pantheon+ (red) and DES-Dovekie (blue). The filled contours are our fiducial fits and dashed contours are the result of switching the entire bias correction off.}
\end{figure}

We start by switching the correction off, which is to say we introduce the distance modulus perturbation $\bm{\epsilon} = +\bm{\delta}_{\rm bias}$. This is not a valid analysis of the data, because the bias is modeling a real selection effect. Still, switching it off provides an indication of how much of the cosmological constraint rests on the correction. In Figure~\ref{fig:1} we present the posteriors of the five parameters with the bias on/off, for both Pantheon+ (red contours) and DES-Dovekie (blue). In both catalogs $\alpha$ and $\beta$ decrease substantially, because selection preferentially removes red and fast-declining SNe near the flux limit. For $\Omega_m$ the catalogs respond differently. Pantheon+ moves from $0.327 \pm 0.019$ to $0.332 \pm 0.020$ ($+0.25\sigma$), while DES-Dovekie moves from $0.331 \pm 0.015$ to $0.404 \pm 0.017$ ($+4.75\sigma$)  (cf. Table~\ref{tab:mcmc_vs_linear}). We define the tolerance of a perturbation as $\sigma_{\Omega_m}/|\delta\Omega_m|$, which is the fraction of it that would shift $\Omega_m$ by $1\sigma$. For DES-Dovekie the tolerance of the full correction is $0.21$: a uniform rescaling of $\bm{\delta}_{\rm bias}$ by $21\%$ would shift $\Omega_m$ by $1\sigma$. For Pantheon+ it is $4.0$.

\begin{table}[h]
      \centering
      \renewcommand{\arraystretch}{1.3}
      \setlength{\tabcolsep}{6pt}
      \begin{tabular}{l c c c c c}
          Catalog & $\sigma_{\Omega_m}$ & $\delta\Omega_m$ (linear) & $\delta\Omega_m/\sigma_{\Omega_m}$ (linear) & $\delta\Omega_m$ (MCMC) & $\delta\Omega_m/\sigma_{\Omega_m}$ (MCMC) \\
          \hline
          Pantheon+ & $0.0194$ & $0.0042$ & $+0.22$ & $0.0049$ & $+0.25$ \\
          DES-Dovekie & $0.0154$ & $0.0698$ & $+4.56$ & $0.0730$ & $+4.75$ \\
      \end{tabular}
      \caption{Shift in $\Omega_m$ when the bias correction is switched off. The linear prediction uses the linear (Fisher) $\sigma_{\Omega_{m}}$.}
      \label{tab:mcmc_vs_linear}
\end{table}

\begin{figure}[!htb]
\centering
\includegraphics[width=\textwidth]{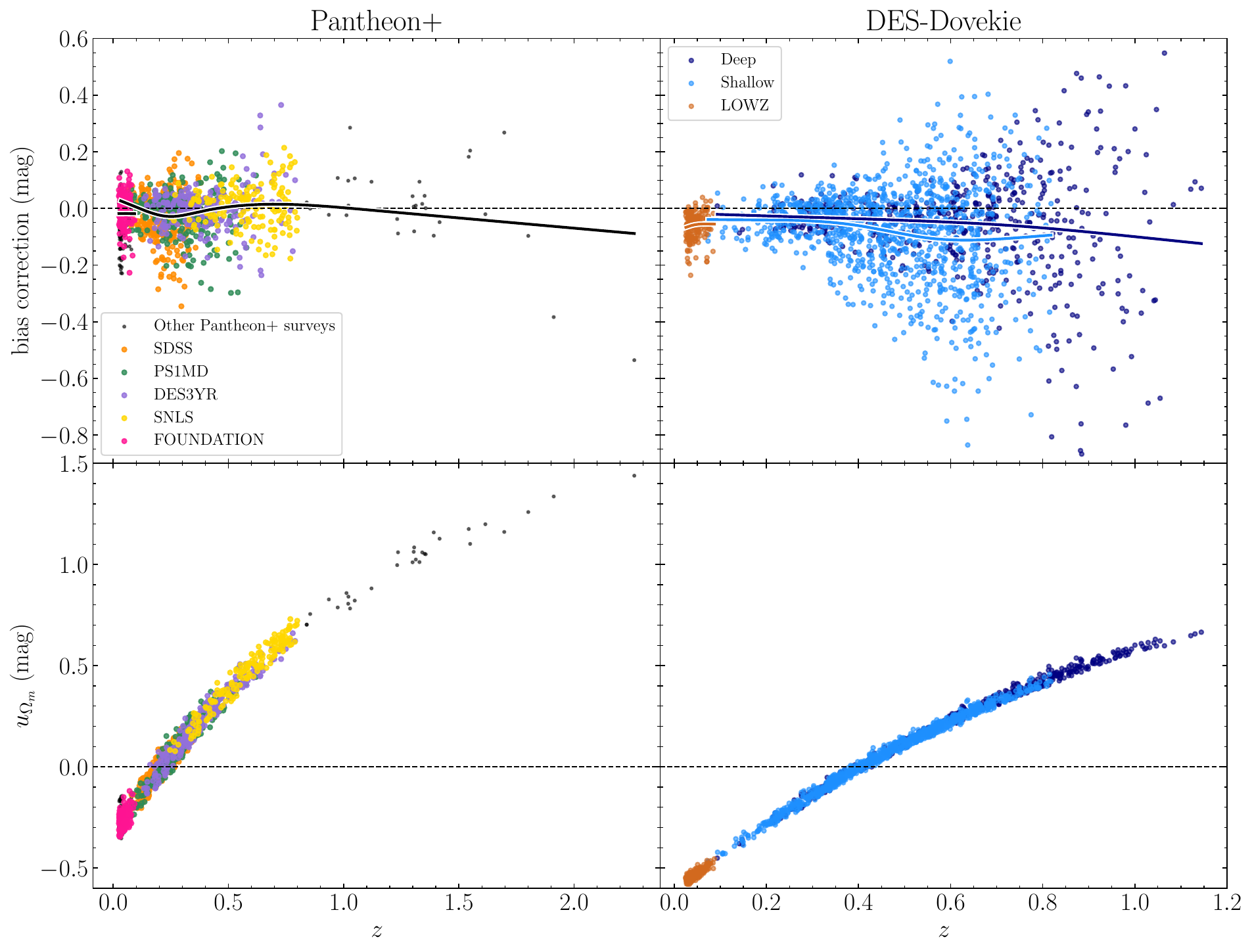}
\caption{\label{fig:2}Top panels : bias correction as a function of redshift for Pantheon+ (left, the five most populous surveys are colored) and DES-Dovekie (right, LOWZ brown, Shallow light blue, Deep dark blue). Solid lines are the smooth component $\bar{\delta}_{\rm bias}(z)$ of Section~\ref{sec:decomp}. Bottom panels: $\bm{u}_{\Omega_m}$ against $z_{\rm HD}$, using the same colour scheme as the top.}
\end{figure}

Figure~\ref{fig:2} provides an explanation for the different bias tolerances of the two catalogs. In the top panels of the figure, we present the bias of each SNe as a function of redshift for Pantheon+ (left) and DES-Dovekie (right). Each sub-survey is uniquely colored, and specifically in the top left panel we present the five most populous surveys within Pantheon+ : SDSS \cite{Sako2018} ($N=319$), PS1MD \cite{Scolnic2018} ($N=267$), DES3YR \cite{Brout2019DES3YR} ($N=203$), SNLS \cite{Conley2011} ($N=160$) and FOUNDATION \cite{Foley2018} ($N=126$), and in the top right DES is decomposed into its external low redshift sample (LOWZ \cite{Foley2018,Hicken2009,Hicken2012,Krisciunas2017}, $N=190$), Shallow ($N=1050$) and Deep ($N=506$). 

The Pantheon+ bias (left panel) has a smaller scatter about zero compared to DES (right panel). In particular, the DES bias scatter increases with redshift and systematically drifts negative on average. Both of these effects are due to Malmquist bias, and are a consequence of SNe being selected near the survey flux limit at higher redshifts. One of the systematics that $\delta_{\rm bias}$ is constructed to remove is this bias, and for this reason it is negative and grows in magnitude closer to the survey limit \cite{KesslerScolnic2017,Vincenzi2024}. Both DES Shallow (light blue) and Deep (dark blue) exhibit the same behaviour, with the Deep sub-sample fanning out at comparatively higher redshift, consistent with its deeper flux limit. 

In contrast, the bias of the Pantheon+ sub-surveys exhibits no common redshift drift (cf. top left panel). Every Pantheon+ object is spectroscopically confirmed, so selection is set by each survey's spectroscopic follow-up rather than by a common imaging depth. These limits differ between surveys, which range from targeted searches of nearby galaxies to rolling searches at intermediate redshift, and each survey covers its own redshift range. Whatever drift an individual survey has is therefore not common to the others, and no coherent trend is present in the combined sample.

To understand why the DES bias perturbation shifts $\Omega_{m}$ towards higher values, we return to the definition $\delta\Omega_{m} = - \langle \bm{u}_{\Omega_{m}}, \bm{\delta}_{\rm bias}\rangle / \lVert \bm{u}_{\Omega_{m}}\rVert^{2}$. The magnitude and sign of $\delta\Omega_{m}$ depends not only on $\bm{\delta}_{\rm bias}$, but also on the behaviour of $\bm{u}_{\Omega_{m}}$ as a function of redshift. In Figure \ref{fig:2} (bottom panels) we present $\bm{u}_{\Omega_{m}}$ for the Pantheon+ (left) and DES-Dovekie (right) data, using the same color scheme as the top panels. The sensitivity $\bm{a}_{\Omega_{m}} = -\partial\bm{\mu}_{\rm th}/\partial \Omega_{m}$ is a monotonically increasing function of $z$ for flat $\Lambda$CDM, and the requirement $\langle \bm{u}_{\Omega_{m}}, \bm{a}_{M_{*}}\rangle = 0$ vertically shifts the curve. This shift creates a sign change in $\bm{u}_{\Omega_{m}}$ for both catalogs, but the vector otherwise retains the monotonically increasing shape of $\bm{a}_{\Omega_{m}}$. The residual scatter in the $\bm{u}_{\Omega_{m}} - z$ relation arises from the orthogonality requirement between $\bm{u}_{\Omega_{m}}$ and the other nuisance parameters $\bm{a}_\alpha, \bm{a}_\beta, \bm{a}_{\Delta M}$. 

The right panels of the figure are sufficient to explain the $\delta \Omega_{m} > 0$ shift generated by toggling the bias off in the DES data. The combination of the bias becoming increasingly negative at high redshift, where the flux limit impacts selection, and the monotonically increasing $\bm{u}_{\Omega_{m}}$ vector which is largest and positive at high-$z$, combines to generate the observed $\delta \Omega_{m} > 0$ perturbation. No such systematic drift arises in Pantheon+ $\bm{\delta}_{\rm bias}(z)$, due to the different selection criteria of the historical surveys and their distribution in redshift relative to the $\bm{u}_{\Omega_{m}}$ zero-crossing.

\subsection{Individual DES fields}
\label{sec:subsplit}

\begin{figure}[!htb]
\centering
\includegraphics[width=0.9\textwidth]{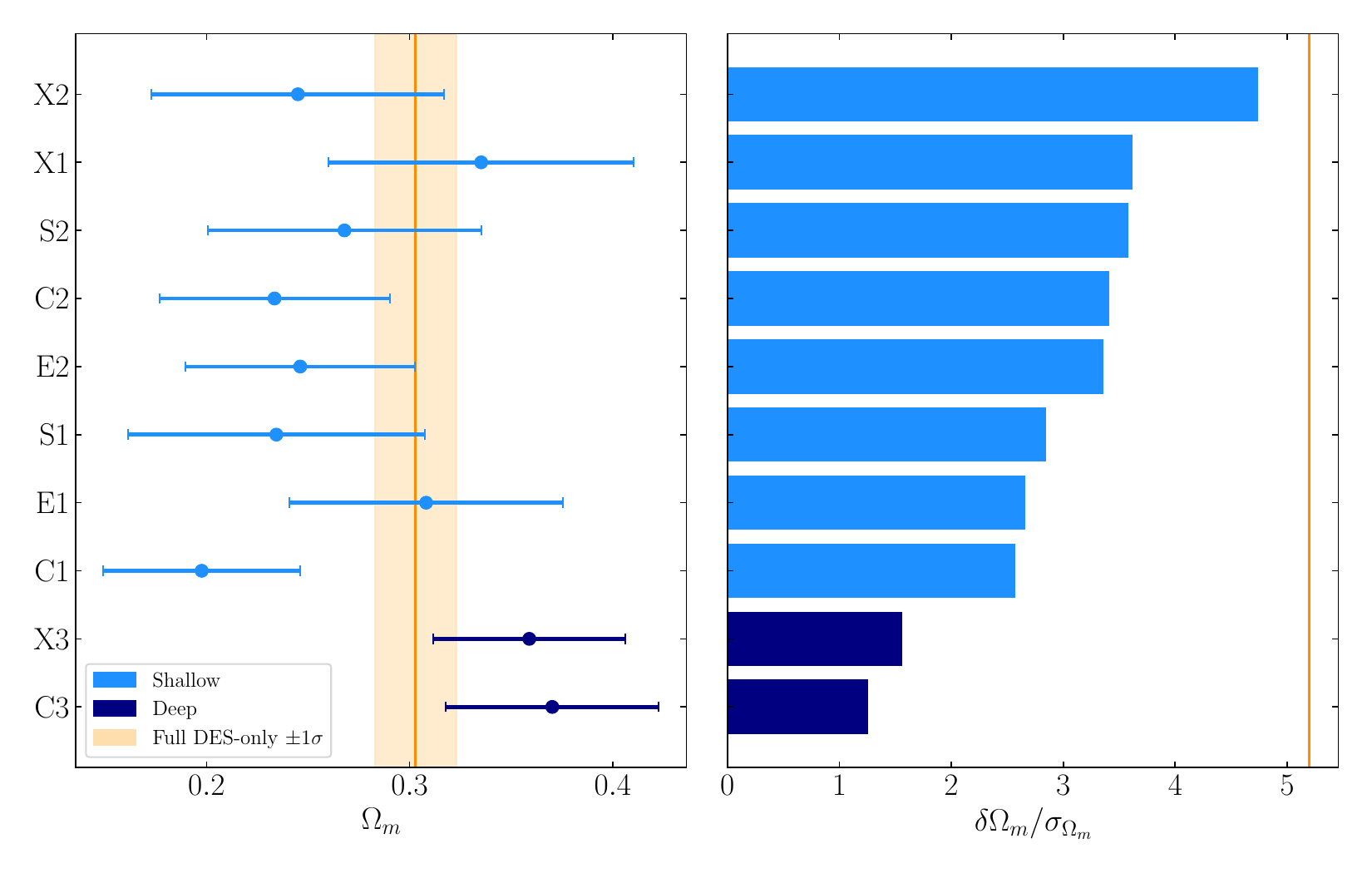}
\caption{\label{fig:perfield}Left panel : $\Omega_m$ for each DES field fitted separately, without LOWZ (Shallow are light blue, Deep are dark blue); the orange vertical band is the combined DES-only fit and $1\sigma$ range. Right panel : bias-off shift $\delta\Omega_m/\sigma_{\Omega_m}$ per field. The vertical orange line is the combined DES-only value.}
\end{figure}

If the effect is generic to flux-limited selection, as we claim, then it should appear in every individual DES sub-field and be weaker where the limit is deeper. To test this, we fit the parameters $(\alpha, \beta, M_{*}, \Delta M, \Omega_{m})$ to each of the ten fields separately, without LOWZ, assigning SNe that appear in overlapping fields to the deeper field. The resulting marginalised posterior on $\Omega_{m}$ for each field is presented in the left panel of  Figure~\ref{fig:perfield}. The light/dark blue points are for the shallow/deep fields, and the vertical orange bar is the constraint from all ten DES fields combined (not including LOWZ). 

In the right panel, we switch the bias off and calculate the corresponding shift $\delta\Omega_{m}$ per field, as in the previous section. We find that switching the bias off raises $\Omega_m$ in every field, by $1.3$--$1.6\sigma$ in the two deep fields and $2.6$--$4.7\sigma$ in the shallow fields ($+5.2\sigma$ for all fields combined, orange vertical line). In the deep fields the flux limit is reached at higher redshift, so at intermediate redshift $\delta_{\rm bias}$ is smaller. The results from the individual fields confirm that the shift is systematic. 

Without LOWZ, the combined DES fields give $\Omega_m = 0.303 \pm 0.020$, $2.1\sigma$ below the full-sample value. We return to this point in Section~\ref{sec:bias_model}.

\subsection{Smooth drift and per-supernova scatter}
\label{sec:decomp}

Next we decompose the bias into a smooth redshift drift and per SNe scatter according to $\delta_{\rm bias} = \bar{\delta}_{\rm bias}(z) + \delta_{\rm scat}(z, c, x_1, M_{\rm host})$, where $\bar{\delta}_{\rm bias}(z)$ is a cubic spline fitted separately to each sample: LOWZ, Shallow and Deep for DES-Dovekie, and the low-redshift surveys ($N=280$) and the rest ($N=979$) for Pantheon+\footnote{Nodes are placed with equal numbers of SNe between them, 3 nodes for low-redshift samples, 4 otherwise.}. The smooth part captures the Malmquist drift, and the scatter captures the dependence on each SN's color, stretch and host mass. This is supported by the fact that the deep $\bar{\delta}_{\rm bias}(z)$ matches the shallow one shifted by $1.35^{+0.37}_{-0.22}$~mag in limiting magnitude, consistent with their depth difference.

\begin{figure}[!htb]
\centering
\includegraphics[width=0.95\textwidth]{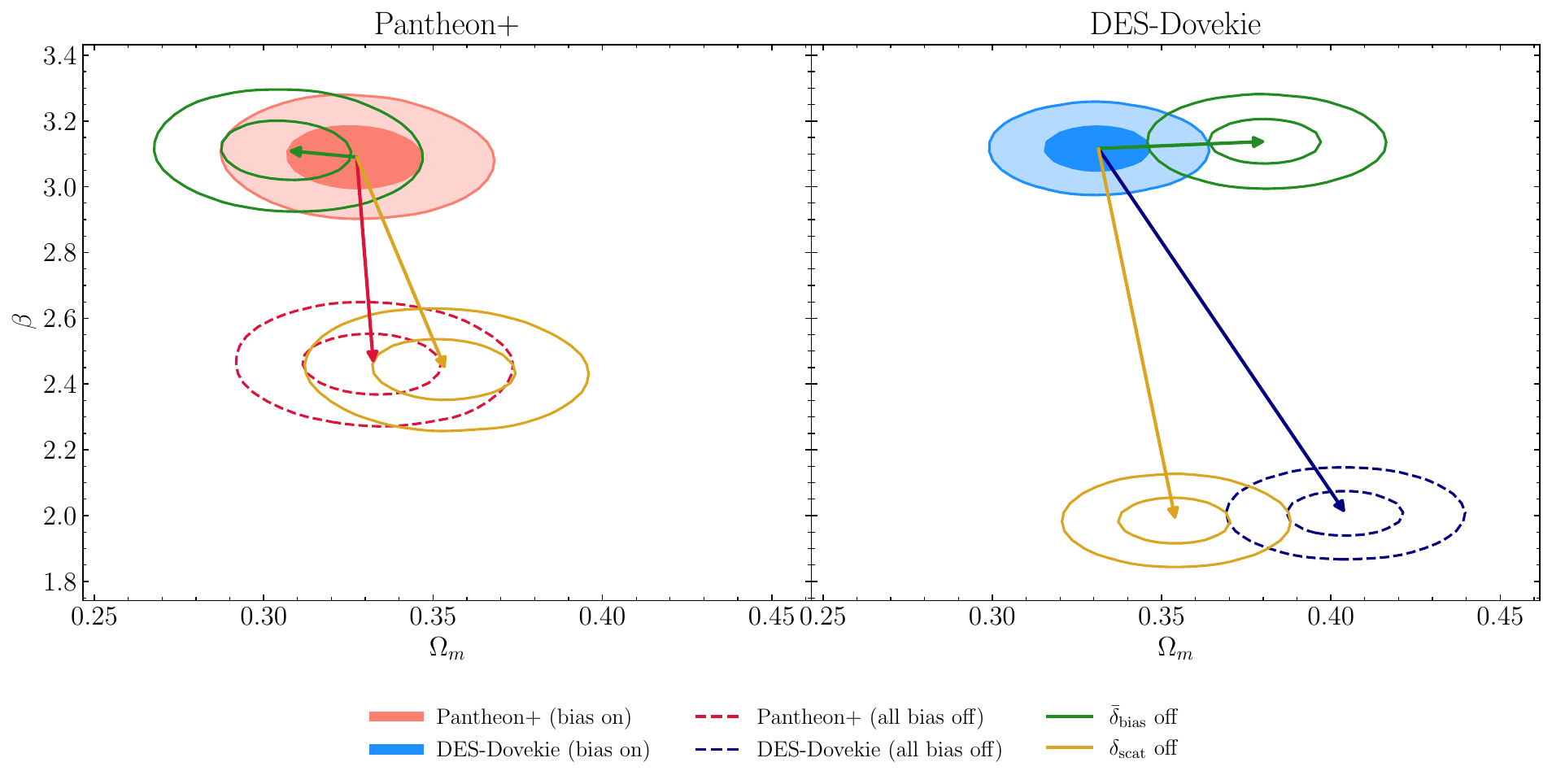}
\caption{\label{fig:bias_split}$\beta$--$\Omega_m$ posteriors for Pantheon+ (left) and DES-Dovekie (right). The filled contours are our fiducial fits, dashed are with the full bias off. The green/yellow empty contours are $\bar{\delta}_{\rm bias}$ or $\delta_{\rm scat}$ switched off.}
\end{figure}

\begin{table}[h]
\centering
\renewcommand{\arraystretch}{1.2}
\begin{tabular}{llccccc}
\hline
\, &  Switched off \,  & \,  $\delta M_*/\sigma_{M_{*}}$ \, & \, $\delta \alpha/\sigma_{\alpha}$ \, & $\delta \beta/\sigma_{\beta}$ \, & \, $\delta (\Delta M)/\sigma_{\Delta M}$ \, & \, $\delta \Omega_m/\sigma_{\Omega_{m}}$ \\
\hline
Pantheon+ & all & $-2.74$ & $-2.95$ & $-7.59$ & $+3.71$ & $+0.25$ \\
 & $\bar{\delta}_{\rm bias}$ & $-2.41$ & $-0.03$ & $+0.24$ & $+0.19$ & $-1.05$ \\
 & $\delta_{\rm scat}$ & $-0.30$ & $-2.93$ & $-7.80$ & $+3.52$ & $+1.36$ \\
\hline
DES-Dovekie & all & $-3.50$ & $-9.22$ & $-19.97$ & $+0.43$ & $+4.75$ \\
 & $\bar{\delta}_{\rm bias}$ & $-3.62$ & $+0.43$ & $+0.40$ & $+0.18$ & $+3.22$ \\
 & $\delta_{\rm scat}$ & $+0.09$ & $-9.50$ & $-20.35$ & $+0.30$ & $+1.47$ \\
\hline
\end{tabular}
\caption{Parameter shifts, in units of the fiducial posterior standard deviation, when the full correction, its smooth part or its scatter is switched off.}
\label{tab:bias_decomposition}
\end{table}

Switching off each bias component in turn separates their effect, as presented in Figure~\ref{fig:bias_split} and Table~\ref{tab:bias_decomposition}. The smooth part (cf. empty green contours) shifts only $M_*$ and $\Omega_m$ whereas the scatter (cf. empty yellow contours) moves $\alpha$, $\beta$ and $\Delta M$. The scatter contains a host-mass step ($\approx -0.059$~mag in Pantheon+, $\approx -0.030$~mag in DES-Dovekie). Removing it shifts the fitted $\Delta M$ by $+3.5\sigma$ in Pantheon+ but only $+0.3\sigma$ in DES-Dovekie, where the large accompanying shifts in $\alpha$ and $\beta$ absorb much of the change. For DES-Dovekie, the shift in $\Omega_m$ is dominated by the smooth drift ($+3.2\sigma$, with tolerance $0.31$). The scatter contributes a much smaller $+1.5\sigma$ shift. For Pantheon+, neither component projects significantly onto $\Omega_m$ and removing either shifts $\Omega_m$ by at most $\approx 1.4\sigma$, in opposite directions.

\section{Marginalising over deformations of the bias}
\label{sec:bias_model}

We now relax the bias using two different parameterizations and marginalise over them. We impose flat priors, so that each fit addresses whether the data prefer the additional freedom, and the resulting $\sigma_{\Omega_{m}}$ shows the posterior uncertainty inflation when leaving the particular deformation of the model unconstrained. 

\begin{enumerate}
\item \emph{Low-redshift offset}, $\Delta M_{\rm low}$. A constant shift $\mu_i \to \mu_i - \Delta M_{\rm low}$ of the low-redshift distance moduli relative to the main sample, representing a mismatch between the bias levels of the anchor and the main survey. This term is degenerate with a relative calibration offset. We adopt a uniform prior $\Delta M_{\rm low} \sim {\cal U}(-1,1)$~mag.
\item \emph{Amplitude}, $s$. The smooth bias component of the main sample is multiplied by an overall amplitude $\bar{\delta}_{\rm bias} \to s\,\bar{\delta}_{\rm bias}$ (DES Shallow and Deep, the non-low-redshift Pantheon+ surveys). This represents a mis-estimated strength of selection. We adopt a uniform prior: $s \sim {\cal U}(-3,5)$.
\end{enumerate}
As we will show later, the low redshift offset is motivated from the data itself, whereas the amplitude $s$ is purely a consistency check.

\begin{figure}[!htb]
\centering
\includegraphics[width=0.95\textwidth]{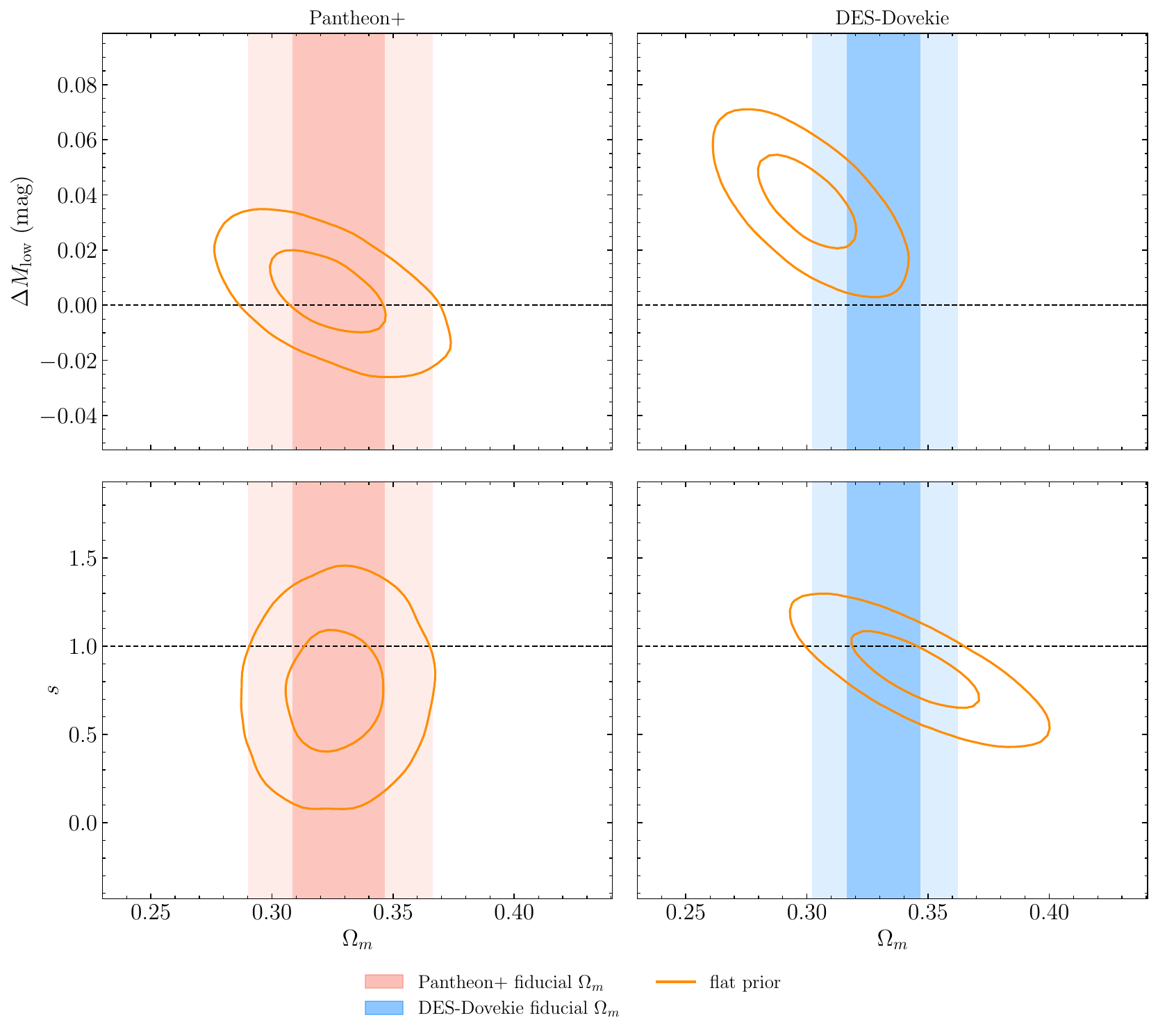}
\caption{\label{fig:bias_templates}Joint posteriors of $\Omega_m$ with $\Delta M_{\rm low}$ (top) and $s$ (bottom), for Pantheon+ (left) and DES-Dovekie (right), with flat priors. The shaded bands are our fiducial fits of $\Omega_m$ ($1\sigma$, $2\sigma$).}
\end{figure}

The results are summarised in Table~\ref{tab:bias_templates} and Figure~\ref{fig:bias_templates}. For each extension we present the fitted parameter, the change in best-fit $\chi^2$ relative to the fiducial fit, and the shift and width of the $\Omega_m$ posterior. The width measures the parameter uncertainty degradation due to the extension, in the sense that if its parameter is correlated with $\Omega_m$, the resulting marginalised uncertainty $\sigma_{\Omega_m}$ will increase.

The DES-Dovekie data are consistent with the simulated amplitude, $s = 0.86 \pm 0.21$ ($\Delta\chi^2 = -0.5$), and prefer a slightly lower amplitude, $s = 0.67 \pm 0.22$ ($1.5\sigma$ below unity), when fitted jointly with $\Delta M_{\rm low}$. However, $s$ is strongly anti-correlated with $\Omega_m$ (correlation coefficient $\rho = -0.80$, cf. Figure~\ref{fig:bias_templates}), meaning that rescaling the high-redshift drift mimics a change in $\Omega_m$. The data therefore constrain the amplitude only to $\approx 20\%$, and leaving it free inflates $\sigma_{\Omega_m}$ by $73\%$. External knowledge of the amplitude reduces this inflation, for example by adding a Gaussian prior of width $\sigma_s$ to the flat-prior posterior gives
\begin{equation}
\label{eq:prior_cost}
\sigma^2_{\Omega_m}(\sigma_s) = \sigma^2_{\Omega_m,\rm flat} \left[ 1 - \rho^2 \, \frac{\sigma^2_{s,\rm flat}}{\sigma^2_{s,\rm flat} + \sigma_s^2} \right] ,
\end{equation}
where $\sigma_{\Omega_m,\rm flat}$ and $\sigma_{s,\rm flat}$ are the flat-prior posterior widths. Keeping the inflation below $10\%$ requires $\sigma_s \approx 0.06$. For Pantheon+, $s$ is uncorrelated with $\Omega_m$ and has practically no impact. 

\begin{table}[h]
\centering
\renewcommand{\arraystretch}{1.2}
\begin{tabular}{llcccc}
\hline
Catalog & Template & Parameter best fit & $\Delta\chi^2$ & $\Delta\Omega_m/\sigma_{\rm fid}$ & $\sigma_{\Omega_{m}}/\sigma_{\rm fid}$ \\
\hline
DES-Dovekie & $\Delta M_{\rm low}$ & $+0.038 \pm 0.018$ & $-5.1$ & $-2.02$ & $1.29$ \\
 & $s$ & $0.86 \pm 0.21$ & $-0.5$ & $+0.89$ & $1.73$ \\
 & both & $s = 0.67 \pm 0.22$, $\Delta M_{\rm low} = +0.046 \pm 0.018$ & $-7.3$ & $-0.45$ & $1.71$ \\
\hline
Pantheon+ & $\Delta M_{\rm low}$ & $+0.004 \pm 0.015$ & $-0.1$ & $-0.19$ & $1.23$ \\
 & $s$ & $0.75 \pm 0.34$ & $-0.6$ & $-0.05$ & $1.00$ \\
 & both & $s = 0.61 \pm 0.38$, $\Delta M_{\rm low} = +0.012 \pm 0.017$ & $-1.2$ & $-0.64$ & $1.30$ \\
\hline
\end{tabular}
\caption{Bias templates (MCMC, flat priors). Parameter posteriors, change in best-fit $\chi^2$ relative to the fiducial fit, and the shift and width of the $\Omega_m$ posterior in units of the fiducial $\sigma$.}
\label{tab:bias_templates}
\end{table}

For the low-z offset, DES-Dovekie mildly prefers $\Delta M_{\rm low} = +0.038 \pm 0.018$~mag ($\Delta\chi^2 = -5.1$), which lowers $\Omega_m$ by $2.0\sigma$ to $0.301 \pm 0.020$, consistent with the DES-only fit of Section~\ref{sec:subsplit}. Fitted jointly with $s$, the offset increases to $+0.046 \pm 0.018$~mag. Pantheon+ shows no such preference. With one extra parameter, $\Delta\chi^2 = -5.1$ is only mildly favored by the Akaike criterion ($\Delta{\rm AIC} = -3.1$), so we consider it as a nuisance parameter that inflates $\sigma_{\Omega_{m}}$ when marginalised rather than a detected offset. The same parametrisation was fitted to DES-SN5YR by Ref.~\cite{Notari:2024zmi}, who found $\delta M = 0.037 \pm 0.017$ in $w_0w_a$CDM combined with CMB and BAO data (see also Ref. \cite{Najera:2026odk}). Ref.~\cite{Ormondroyd:2025phk} found that the preference persists in the recalibrated Dovekie release when combined with DESI BAO and our SN-only fit confirms it. In an SN-only fit of flat $\Lambda$CDM, the offset is anti-correlated with $\Omega_m$ ($\rho = -0.67$). In $w_{0}w_{a}$CDM, the low- versus high-redshift residual could potentially be absorbed by $w_{0}$ and $w_{a}$. 

Leaving both parameters $s$ and $\Delta M_{\rm low}$ free increases $\sigma_{\Omega_m}$ by $71\%$ for DES-Dovekie and $30\%$ for Pantheon+. This is a conservative inflation of the uncertainties due to the additional freedom. The official $C_{\rm sys}$ already propagates bias-related uncertainties through alternative simulations, so the extensions considered here could double count them. 

The $\Delta M_{\rm low}$ fit uses DES-Dovekie alone, with its own bias correction and covariance. Independent evidence that the relative bias level of the low-redshift anchor is uncertain at this level comes from comparing pipelines. For SNe common to both catalogs, Ref.~\cite{Efstathiou2024} found a low- versus high-redshift contrast of $\approx 0.04$~mag in the final distance moduli of DES-SN5YR and Pantheon+. Ref.~\cite{Vincenzi2025} estimated $0.042$~mag and decomposed it into $0.018$~mag from updates to the intrinsic-scatter model and host-mass estimates, $0.016$~mag from the different selection functions of the spectroscopic Pantheon+ and photometric DES samples, and $0.008$~mag unexplained. Low-redshift offsets of this size have been fitted to DES-SN5YR \cite{Notari:2024zmi,Ormondroyd:2025phk,Huang:2025som} and reported in recent DES data \cite{Watkins:2026lkh}. Here we measure how much of this offset comes from the bias correction, using the Dovekie release. 

\begin{figure}[!htb]
  \centering
  \includegraphics[width=0.7\textwidth]{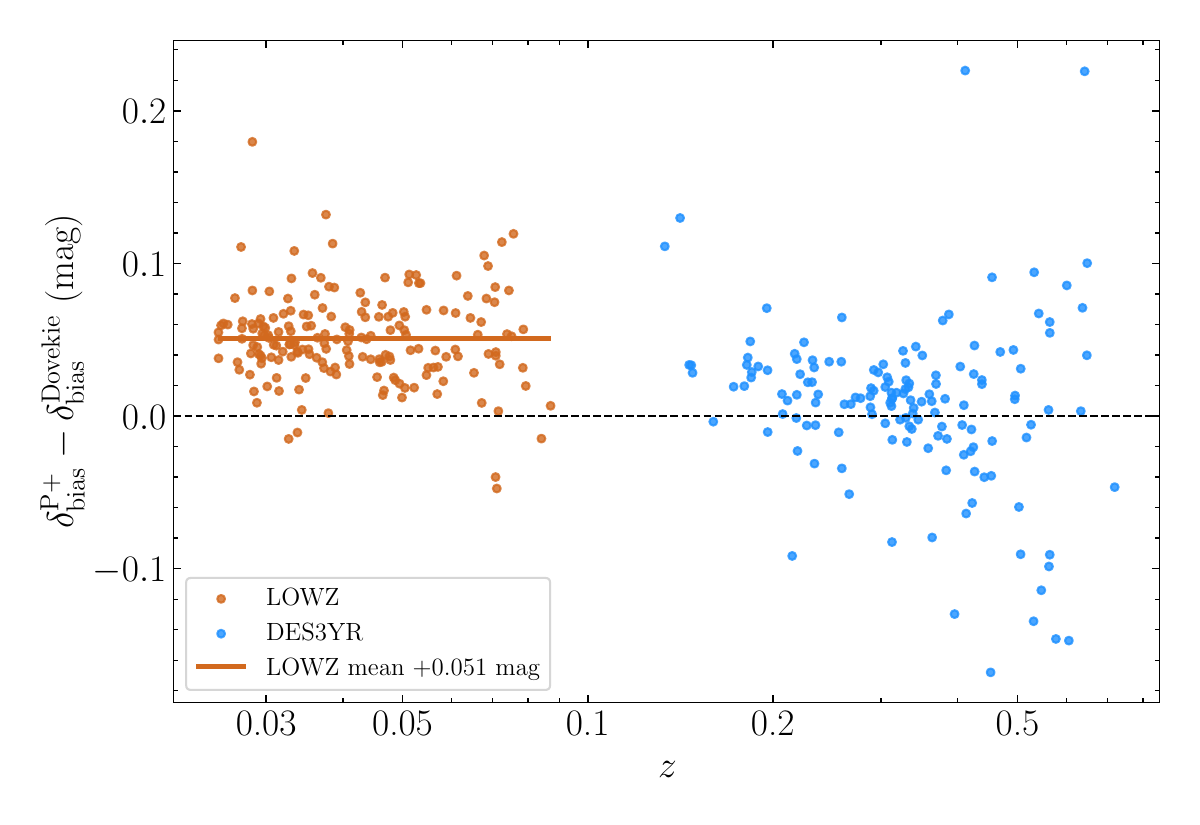}
  \caption{\label{fig:test2_delta}Difference between the Pantheon+ and DES-Dovekie bias corrections, $\Delta \delta_{{\rm bias}, i}$ (Eq.~\ref{eq:delta_pipeline}), for the 332 SNe common to both catalogs. Brown: low-redshift anchor; blue: DES3YR. The line marks the mean low-redshift offset, $+0.051$~mag.}
\end{figure}

For the 332 SNe in both catalogs (184 low-redshift, 148 DES3YR), the difference
\begin{equation}
  \Delta \delta_{{\rm bias}, i} \equiv \delta_{{\rm bias},i}^{\rm P+} - \delta_{{\rm bias},i}^{\rm Dovekie}
  \label{eq:delta_pipeline}
\end{equation}
compares two pipelines' corrections for identical objects (Figure~\ref{fig:test2_delta}). Any global constant difference is absorbed by $M_*$, so only the difference between subsamples is meaningful (that is, the zero line is arbitrary). For the low-redshift objects $\Delta \delta_{{\rm bias}, i}$ is nearly constant, with mean $+0.051 \pm 0.002$~mag, and for the DES3YR objects it is $+0.008 \pm 0.005$~mag. This motivates the $\Delta M_{\rm low}$ offset template used in this work. As shown above, the DES-Dovekie data, analysed with a free LOWZ bias offset, mildly prefer $\Delta M_{\rm low} = +0.038 \pm 0.018$~mag, comparable to the Pantheon+/Dovekie measured difference, while Pantheon+ prefers no offset. For comparison, the two DES releases (Dovekie and DES-SN5YR) differ by only $0.015 \, {\rm mag}$ at low redshift (cf. Ref.\cite{10.1093/mnras/stag1868}). 

Ref.~\cite{Vincenzi2025} noted that bias corrections for SNe common to both catalogs do not need to agree, and the per-object difference does not indicate an error in either pipeline. This argument is most applicable to the DES3YR data, which are selected differently in Pantheon+ and DES, but their difference is small ($\sim + 0.008 \, {\rm mag}$). The low-redshift objects are from the same surveys in both catalogs, so the $\sim 0.05\, {\rm mag}$ offset is due to different selection and SN population modelling choices. Our comparison cannot specify which choices cause the offset.

\section{Bias templates in \texorpdfstring{$w_0w_a$}{w0wa}CDM with BAO and CMB}
\label{sec:w0wa}

So far we have restricted our analysis to flat $\Lambda$CDM and supernova data. However, the most pertinent question is whether the preference for evolving dark energy found when supernovae are combined with BAO and CMB data~\cite{DESIDR2} is affected by the SNe modelling choices. In this section we repeat the template analysis of Section~\ref{sec:bias_model} in a $w_0w_a$CDM cosmology, with the equation of state $w(a) = w_0 + w_a(1-a)$~\cite{Chevallier2001,Linder2003}, and combine each SN catalog with DESI DR2 BAO and a CMB prior. We test how the amplitude $s$ and low-redshift offset $\Delta M_{\rm low}$ change the $w_0$--$w_a$ posterior and the significance of the departure from $\Lambda$CDM.

We use the 13 DESI DR2 BAO measurements of $D_M/r_d$, $D_H/r_d$ and $D_V/r_d$ with their covariance~\cite{DESIDR2}. For the CMB we adopt the compressed data vector $(\theta_*, \omega_b, \omega_{bc})$ from \cite{DESIDR2}, where $\omega_{bc} = \omega_b + \omega_c$. We use the same supernova data and likelihood as in Section~\ref{sec:lin}, and the same bias decomposition into a smooth component $\bar\delta_{\rm bias}(z)$ and scatter. We sample the cosmological $(\omega_b, \omega_{bc}, h, w_0, w_a)$ and nuisance $(\alpha, \beta, M_*, \Delta M, s, \Delta M_{\rm low})$ parameters with \texttt{emcee}~\cite{Foreman-Mackey:2012any}, with flat priors $w_0 \in (-3, 1)$, $w_a \in (-3, 2)$ and $w_0 + w_a < 0$, as in Ref.~\cite{DESIDR2}. We quantify the preference for any particular model with a simple $\Delta\chi^2 \equiv \chi^2_{\rm bf}(\Lambda {\rm CDM}) - \chi^2_{\rm bf}$. In what follows we quote the preference for evolving dark energy as $\Delta\chi^2_{\rm bf}$ between $w_0w_a$CDM and $\Lambda$CDM with the same bias templates varied, converted to a Gaussian significance for two degrees of freedom.

\begin{figure}
  \centering
  \includegraphics[width=0.6\textwidth]{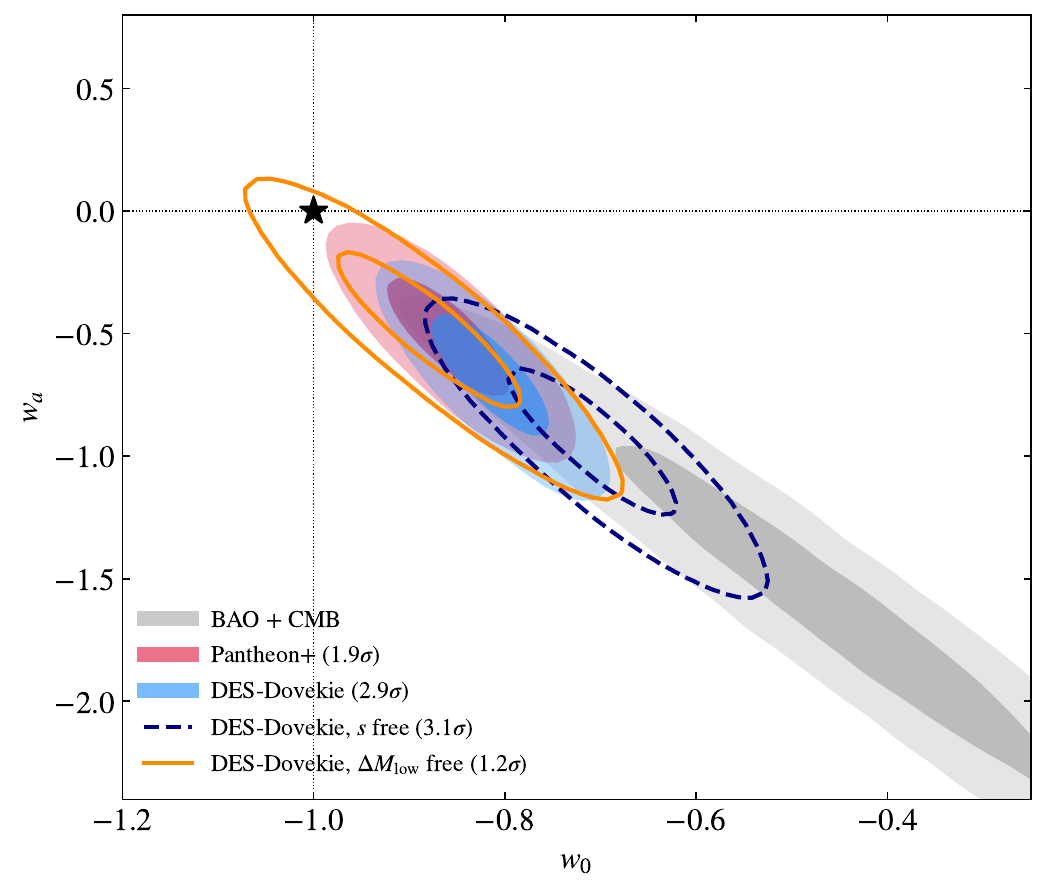}
  \caption{Marginalised $w_0$--$w_a$ posteriors (68\% and 95\%) for SN + DESI DR2 BAO + CMB. We adopt different data sets and models -- BAO + CMB alone (Grey), Pantheon+ and DES-Dovekie with the fiducial bias correction (filled red and blue), DES-Dovekie with the amplitude $s$ free (Dashed navy), DES-Dovekie with the low-redshift offset $\Delta M_{\rm low}$ free (Solid orange). The star marks $\Lambda$CDM. The significance of the departure from $\Lambda$CDM is given in brackets.}
  \label{fig:w0wa}
\end{figure}

\begin{table*}
  \begin{tabular}{lllcccccccc}
    \hline\hline
    Catalog & Model & Bias & $w_0$ & $w_a$ & $\Omega_m$ & $s$ & $\Delta M_{\rm low}$ & $\chi^2_{\rm bf}$ & $\Delta\chi^2\,(\Delta N)$ & $\Delta\chi^2_{w}$ \\
    \hline
    DES-Dovekie & $\Lambda$CDM & none                 & --                 & --               & $0.302 \pm 0.004$ & --              & --                 & 1647.4 & --       & -- \\
                & $w_0w_a$     & none                 & $-0.812 \pm 0.057$ & $-0.68 \pm 0.24$ & $0.313 \pm 0.005$ & --              & --                 & 1636.3 & 11.1 (2) & 11.1 (2.9$\sigma$) \\[3pt]
                & $\Lambda$CDM & $s$                  & --                 & --               & $0.302 \pm 0.004$ & $1.14 \pm 0.13$ & --                 & 1646.1 & 1.3 (1)  & -- \\
                & $w_0w_a$     & $s$                  & $-0.704 \pm 0.087$ & $-0.96 \pm 0.30$ & $0.325 \pm 0.009$ & $0.64 \pm 0.21$ & --                 & 1633.3 & 14.1 (3) & 12.8 (3.1$\sigma$) \\[3pt]
                & $\Lambda$CDM & $\Delta M_{\rm low}$ & --                 & --               & $0.301 \pm 0.004$ & --              & $+0.037 \pm 0.012$ & 1638.5 & 8.9 (1)  & -- \\
                & $w_0w_a$     & $\Delta M_{\rm low}$ & $-0.874 \pm 0.095$ & $-0.51 \pm 0.32$ & $0.308 \pm 0.009$ & --              & $+0.018 \pm 0.022$ & 1635.6 & 11.8 (3) & 3.0 (1.2$\sigma$) \\[3pt]
                & $\Lambda$CDM & both                 & --                 & --               & $0.301 \pm 0.004$ & $0.79 \pm 0.17$ & $+0.050 \pm 0.017$ & 1637.1 & 10.3 (2) & -- \\
                & $w_0w_a$     & both                 & $-0.776 \pm 0.112$ & $-0.75 \pm 0.36$ & $0.318 \pm 0.011$ & $0.62 \pm 0.21$ & $+0.022 \pm 0.022$ & 1632.3 & 15.1 (4) & 4.8 (1.7$\sigma$) \\
    \hline
    Pantheon+   & $\Lambda$CDM & none                 & --                 & --               & $0.302 \pm 0.004$ & --              & --                 & 1141.0 & --       & -- \\
                & $w_0w_a$     & none                 & $-0.856 \pm 0.061$ & $-0.53 \pm 0.23$ & $0.310 \pm 0.006$ & --              & --                 & 1135.1 & 5.9 (2)  & 5.9 (1.9$\sigma$) \\[3pt]
                & $\Lambda$CDM & $s$                  & --                 & --               & $0.302 \pm 0.004$ & $0.71 \pm 0.34$ & --                 & 1140.3 & 0.8 (1)  & -- \\
                & $w_0w_a$     & $s$                  & $-0.837 \pm 0.063$ & $-0.61 \pm 0.24$ & $0.311 \pm 0.006$ & $0.50 \pm 0.35$ & --                 & 1133.1 & 7.9 (3)  & 7.2 (2.2$\sigma$) \\[3pt]
                & $\Lambda$CDM & $\Delta M_{\rm low}$ & --                 & --               & $0.301 \pm 0.004$ & --              & $+0.013 \pm 0.012$ & 1140.0 & 1.1 (1)  & -- \\
                & $w_0w_a$     & $\Delta M_{\rm low}$ & $-0.807 \pm 0.089$ & $-0.67 \pm 0.30$ & $0.315 \pm 0.009$ & --              & $-0.013 \pm 0.018$ & 1134.6 & 6.4 (3)  & 5.3 (1.8$\sigma$) \\[3pt]
                & $\Lambda$CDM & both                 & --                 & --               & $0.301 \pm 0.004$ & $0.53 \pm 0.36$ & $+0.019 \pm 0.013$ & 1138.2 & 2.9 (2)  & -- \\
                & $w_0w_a$     & both                 & $-0.817 \pm 0.090$ & $-0.67 \pm 0.31$ & $0.313 \pm 0.009$ & $0.54 \pm 0.36$ & $-0.005 \pm 0.019$ & 1133.0 & 8.0 (4)  & 5.2 (1.8$\sigma$) \\
    \hline\hline
  \end{tabular}
  \caption{SN + DESI DR2 BAO + CMB in flat $\Lambda$CDM and $w_0w_a$CDM, with the bias templates of Section~\ref{sec:bias_model} (MCMC, flat priors). Posterior means and standard deviations, the best-fit $\chi^2_{\rm bf}$ (SN + BAO + CMB), and its improvement $\Delta\chi^2 = \chi^2_{\rm bf}(\Lambda{\rm CDM}) - \chi^2_{\rm bf}$ relative to $\Lambda$CDM. The number of additional parameters relative to base $\Lambda$CDM is given in brackets ($\Delta N$).}
  \label{tab:w0wa}
\end{table*}

The results are presented in Figure~\ref{fig:w0wa} and Table~\ref{tab:w0wa}. With the fiducial bias correction, DES-Dovekie + BAO + CMB prefers evolving dark energy at $2.9\sigma$ ($\Delta\chi^2 = 11.1$), and Pantheon+ + BAO + CMB at $1.9\sigma$. These values are lower than the published ones, mainly because the compressed CMB prior is weaker than the full CMB likelihood and our sample selection choices.

For DES-Dovekie, leaving $s$ free does not weaken the evidence for evolving dark energy. The contour moves along the $w_{0}-w_{a}$ degeneracy direction towards the BAO + CMB posterior, away from $\Lambda$CDM. The amplitude is consistent with the simulated value, but is slightly low, $s = 0.64 \pm 0.21$, compared with $s = 1.14$ at the $\Lambda$CDM best fit with the same data. The amplitude is strongly correlated with the dark energy parameters ($\rho \simeq -0.7$ with $w_0$ and $+0.6$ with $w_a$), but the data-preferred amplitude does not move the posterior toward $\Lambda$CDM. For Pantheon+, where $s$ is weakly correlated with $w_0$ and $w_a$ ($|\rho| \lesssim 0.25$), varying it changes the posterior very little.

In contrast, leaving $\Delta M_{\rm low}$ free reduces the DES-Dovekie preference for evolving dark energy to $1.2\sigma$. The contour shifts towards $\Lambda$CDM and coincides closely with the Pantheon+ posterior. In $w_0w_a$CDM the fitted offset is $\Delta M_{\rm low} = +0.018 \pm 0.022$\,mag, compared with $+0.038 \pm 0.018$\,mag in the supernova-only $\Lambda$CDM fit of Section~\ref{sec:bias_model}. The offset and the dark energy parameters absorb the same contrast between low- and high-redshift residuals ($\Delta M_{\rm low}$ is correlated with $w_0$ at $\rho = -0.81$). In $\Lambda$CDM, the offset alone improves the fit by $\Delta\chi^2 = 8.9$ with one parameter, comparable to the $11.1$ gained by $w_0$ and $w_a$ with two (Table~\ref{tab:w0wa}). The two descriptions are equally favoured by the Akaike criterion ($\Delta{\rm AIC} = -6.9$ and $-7.1$ relative to $\Lambda$CDM). The data therefore cannot distinguish an evolving dark energy from a low-redshift offset. This is consistent with Refs.~\cite{Notari:2024zmi,Ormondroyd:2025phk,Ong:2026tta} for the DES samples. Pantheon+ again prefers no offset, $\Delta M_{\rm low} = -0.013 \pm 0.018$\,mag, and the evolving dark energy significance is practically unchanged ($1.8\sigma$).

Varying both $s$ and $\Delta M_{\rm low}$ together leaves the DES-Dovekie posterior centered close to the fiducial one, with an evolving dark energy preference of $1.7\sigma$. The two templates pull the contour in opposite directions along the degeneracy, so their effects on the best fit largely cancel, with both enlarging the uncertainty. Both shifts lie along the axis between $\Lambda$CDM and the DESI-preferred evolving dark energy region, as found for other systematics \cite{Dhawan2025}.


\section{Discussion}
\label{sec:discuss}

In this work we have considered the impact of the bias correction on cosmological parameter inference. Ref.~\cite{Efstathiou2024} argued that the BBC corrections are constructed within a single framework, have not been independently tested, and must be accurate at the percent level for unbiased cosmology. Our results address this partially. Within the confines of the standard $\Lambda$CDM model, the relevant requirement is accuracy along the single direction $\bm{u}_{\Omega_m}$ in data space. Along that direction, a rescaling of the DES-Dovekie correction must be accurate to $21\%$ for a $1\sigma$ shift in $\Omega_{m}$, and the high-redshift amplitude to $\approx 6\%$ for a $10\%$ loss of precision, while the Pantheon+ best fit is practically insensitive to the bias correction. We attribute this large difference between the two pipelines' responses to $\delta_{\rm bias}$ to the heterogeneity of Pantheon+, the overlapping sub-surveys not being subject to a single flux limit and the redshift distribution of the samples relative to the $\bm{u}_{\Omega_{m}}$ zero-crossing. 

Relaxing the bias along two reasonably well-motivated directions, the DES-Dovekie data are consistent with the simulated amplitude of the redshift drift $\bar{\delta}_{\rm bias}(z)$, $s = 0.86\pm 0.21$, but cannot test it to reasonable precision, and they mildly prefer a low-redshift offset $\Delta M_{\rm low} = +0.038 \pm 0.018$~mag comparable to the measured difference between the Pantheon+ and Dovekie corrections. This is not an independent validation of BBC, which could be achieved using a forward model of selection such as refs. \cite{Rubin:2023jdq,Karchev2023,Grayling2024,Karchev:2024zpu,Boyd2026} applied to the same data. We have only tested two shapes in this work. Any change that mimics the redshift dependence of $\bm{u}_{\Omega_{m}}$ would be degenerate with $\Omega_{m}$ and could not be distinguished by SN data alone.  

The two templates play different roles. The low-redshift offset is an empirically motivated nuisance parameter. The Pantheon+ and Dovekie corrections differ by $0.043 \pm 0.005$\,mag between the low-redshift and DES3YR supernovae (cf. Figure~\ref{fig:test2_delta}), and the DES-Dovekie data alone prefer an offset of similar size. Marginalising over it is therefore a reasonable extension of the fiducial analysis, and doing so reduces the DES-Dovekie preference for evolving dark energy from $2.9\sigma$ to $1.2\sigma$, bringing it into agreement with Pantheon+. The amplitude $s$ has no empirical motivation and we consider it a robustness test, in the sense of quantifying how accurately the redshift scaling needs to be modeled. Rescaling the simulated selection drift, which is the dominant term along $u_{\Omega_m}$ in $\Lambda$CDM, inflates the $w_0$--$w_a$ uncertainty substantially but does not move the posterior towards $\Lambda$CDM. In Pantheon+, neither $s$ nor $\Delta M_{\rm low}$ alters our results. 

We expect that future SNe samples will be flux-limited similarly to DES, including future Rubin data, and will therefore inherit a similar negative drift at high redshift where $\bm{u}_{\Omega_m}$ is largest. The cosmological constraints from these surveys will rest on the accuracy of the simulated selection function, and the linear machinery presented here is a computationally cheap way to test how modelling choices propagate. If the low-redshift offset reflects differences in how the two pipelines model the bias correction rather than selection, then an analysis of both samples through a common pipeline should largely remove it and lower the DES $\Omega_m$. The lower value found by Unite \cite{Camilleri2026Unite} is consistent with this. 


Our bias perturbations are deformations of the selection correction. A different class of proposed systematic, a luminosity evolution with progenitor age \cite{Kang:2019azh,10.1093/mnras/staf497,Chung:2025cgv}, acts on the standardised magnitudes directly and would shift the dark energy posteriors significantly if present and unaccounted for. The claim is contested by Ref.~\cite{Wiseman:2026nty}, who argue that the effect is modest and already accommodated by the host-mass standardisation -- the central issue is the age--luminosity slope \cite{Chung:2026jhm}. We do not include it here, since a consistent treatment would require rebuilding the bias simulations and covariance with an age-dependent population. If consistently implemented, its effect on $\Omega_m$ would follow from the same projection used here, a redshift-dependent shift of the distance moduli moves $\Omega_m$ via its overlap with $\bm{u}_{\Omega_m}$ (cf. equation ~\ref{eq:delom}). 

\acknowledgements{SA is supported by a KIAS Individual Grant (PG055703) at Korea Institute for Advanced Study (KIAS). The authors thank the Pantheon+, DES Supernova and DESI collaborations for making their data products publicly available. During the preparation of this work, the authors used Claude (Opus 5.5, Anthropic) for generating Python scripts for figures and coding assistance for the statistical analysis. All AI-suggested code edits were reviewed and approved by the authors, who take full responsibility for the content of this work, including all ideas, analysis and results. }

\bibliography{snia}{}
\bibliographystyle{JHEP}

\end{document}